# Non-Gaussian *1/f* Noise as a Probe of Correlated Skyrmion Dynamics in Magnetic Heterostructure

Preet Kamal[1], Saroj Kumar Mishra[2,3], Sudeshna Samanta[4], Jyoti Ranjan Mohanty[2] and Debangsu Roy*[1]

[1]*Department of Physics, Indian Institute of Technology Ropar, Punjab 140001, India*

[2]*Nanomagnetism and Microscopy Laboratory, Department of Physics, Indian Institute of Technology Hyderabad, Kandi, Sangareddy 502285, India*

[3]*Department of Physic, Indian Institute of Technology Madras, Chennai, Tamil Nadu 600036, India*

[4]*GITAM University, Department of Physics, Bengaluru 562163, Karnataka, India*

**Abstract:** Taking advantage of the anomalous Hall effect, we use low-frequency resistance fluctuations of the Hall voltage to study magnetisation dynamics at room temperature in $Ta/Pt/[Pt/Co/Fe/Ir]_5/Pt$ multilayer hosting magnetic skyrmions. The noise power spectral density follows a $1/f^{\alpha}$ dependence with $\alpha \approx 1.7$ at all fields, so its spectral shape is insensitive to the magnetic texture. In contrast, the second spectrum of the fluctuations distinguishes the skyrmion phase from the stripe domain states. The noise is Gaussian in the stripe domain states but becomes strongly non-Gaussian in the isolated-skyrmion state with an excess that rises towards low frequencies. These results indicate correlated magnetization dynamics in the skyrmion phase and establish the second spectrum of the Hall noise as a sensitive electrical probe of skyrmion dynamics.

Magnetic skyrmions are topologically nontrivial spin textures stabilized by the interfacial Dzyaloshinskii-Moriya interaction in multilayers with broken inversion symmetry[1-3]. Their nanoscale size and room-temperature stability make them candidates for memory[4], logic[5], and probabilistic[6, 7] and neuromorphic computing[8]. In sputtered multilayers, structural disorder pins the skyrmions. At a fixed field and at currents too low to drive them, they can still nucleate, annihilate or deform through thermal activation over the pinning barriers[9, 10]. These events add noise to the Hall signal that reads a skyrmion bit in memory and logic devices[11, 12], but provide the randomness exploited in probabilistic computing[6, 7, 13]. In both cases, it matters whether skyrmions switch independently or collectively. Collective switching would corrupt several neighbouring bits at once in memory devices and correlate the random bits in probabilistic computing.

Distinguishing between these two cases requires a probe that follows the switching of skyrmions in time across an entire device. The techniques commonly used to identify skyrmions in multilayers do not provide such access. Magnetic imaging, such as magnetic force microscopy and X-ray microscopy[2, 3, 14], provides static snapshots over a micrometre-scale field of view and cannot follow slow, intermittent rearrangements across a device. The topological Hall effect is small in multilayers and its interpretation remains debated[15, 16]. The anomalous Hall voltage, in contrast, is proportional to the out-of-plane (OOP) magnetization averaged over the device[17], so its fluctuations at a fixed field provide direct electrical access to these switching events.

Fluctuations of an electrical signal are conveniently characterized by their power spectral density,

$$S_v(f) = \lim_{T \to \infty} \frac{1}{T} \left| \int_0^T \delta V(t) e^{-i2\pi ft} dt \right|^2$$

where $\delta V(t)$ is the deviation of the voltage from its mean. The frequency dependence of $S_v(f)$ reflects the nature of the underlying dynamics[18, 19]. A frequency-independent spectrum indicates uncorrelated white noise, whereas a $1/f^2$ spectrum arises from random-walk-like trajectories or from abrupt, step-like changes of the signal[19]. Between these limits, a broad $1/f^{\alpha}$ spectrum emerges from an ensemble of two-state fluctuators, each switching randomly between two configurations[18] . Noise spectroscopy based on this picture has characterized the dynamics of superconducting vortices[20], charge density waves[21] and magnetic domain walls[22].

Experimental studies of skyrmion noise have so far relied on the power spectral density. The collective flow of a skyrmion lattice in a bulk magnet produces narrow-band noise at a characteristic frequency set by the lattice motion[23]. A single pinned skyrmion in a thin film generates $1/f^{\alpha}$ noise with $\alpha \approx 1.0$-$1.4$, from random telegraph noise when its wall fluctuates between two pinned positions[24]. In ferromagnetic multilayers, anomalous Hall noise follows a $1/f^{\alpha}$ spectrum in which Barkhausen-like steps contribute a $1/f^{2}$ component and quasistationary domain configurations produces a $1/f$ component[25, 26]. These studies interpret the spectrum in terms of independent fluctuators. The power spectral density, however, is a second-order statistic. It depends only on the number of fluctuators and the square of their individual contributions, and therefore cannot distinguish noise produced by many independent switching events from noise produced by a few correlated rearrangements[19, 27]. In a dense skyrmion ensemble, where neighbouring skyrmions interact and share pinning sites, the power spectrum alone cannot reveal whether the skyrmions switch independently or collectively.

This information is contained in the higher-order statistics of the resistance fluctuations. The second spectrum, the power spectrum of the fluctuating noise power, is a fourth-order statistic that remains at a Gaussian reference level when the noise arises from many independent fluctuators and rises above it when the fluctuators are correlated[27, 28]. Its non-Gaussian component has revealed correlated dynamics in spin glasses[29], at metal-insulator transitions[30], in the flow of pinned superconducting vortices[31], during martensitic transformations[32], close to the Berezinskii-Kosterlitz-Thouless transition in superconducting films[33] and in suspended graphene[34]. The use of the second spectrum to probe metastable skyrmion dynamics has so far only been suggested[10], and to our knowledge it has not yet been tested experimentally.

In this paper, we use electrical noise to probe the magnetization fluctuations of a Pt/Co/Fe/Ir multilayer at room temperature, from the labyrinthine domain state through the skyrmion phase to near saturation. We use a low excitation current of 100 µA, because larger currents exert spin-orbit torques and Joule heating that can drive, nucleate or annihilate skyrmions[9, 14, 35], and would therefore perturb the thermally activated dynamics. The Hall-voltage time series shows Barkhausen-like switching between metastable configurations within the skyrmion window. The power spectral density follows $1/f^{\alpha}$ with $\alpha \approx 1.7$ at all fields, and its spectral shape carries no signature of the skyrmion phase. The second spectrum, in contrast, is consistent with Gaussian statistics in the labyrinth and stripe states and becomes non-Gaussian in the isolated-skyrmion state. The second spectrum thus identifies the skyrmion phase without imaging or the topological Hall effect. These results indicate correlated magnetization dynamics in the skyrmion phase of a disordered multilayer, and establish the second spectrum of the Hall noise as an electrical probe of spin-texture dynamics.

The sample studied in this work is a Ta(3 nm)/Pt(5 nm)/[Pt(1 nm)/Co(0.5 nm)/Fe(0.7 nm)/Ir(1 nm)]×5/Pt(2 nm), [Fig.1(a)], multilayer stack grown on a thermally oxidized Si substrate by DC magnetron sputtering at room temperature, with a base pressure of $2 \times 10^{-8}$ Torr and an Ar working pressure of $4.1 \times 10^{-3}$ Torr. The Ta and Pt seed layer promotes a smooth, textured growth, while the five repeats of the Pt/Co/Fe/Ir unit provide the broken inversion symmetry at the Co/Pt and Fe/Ir interfaces that is required to stabilize an interfacial Dzyaloshinskii-Moriya interaction of sufficient strength to host magnetic skyrmions in an out-of-plane (OOP) field. The 2 nm Pt capping layer protects the stack from oxidation. The film was patterned into a Hall-cross device with area of $360 \times 60\ \mu m^2$ using standard UV photolithography, with voltage probes separated along the current direction, as shown in Fig. 1(a).

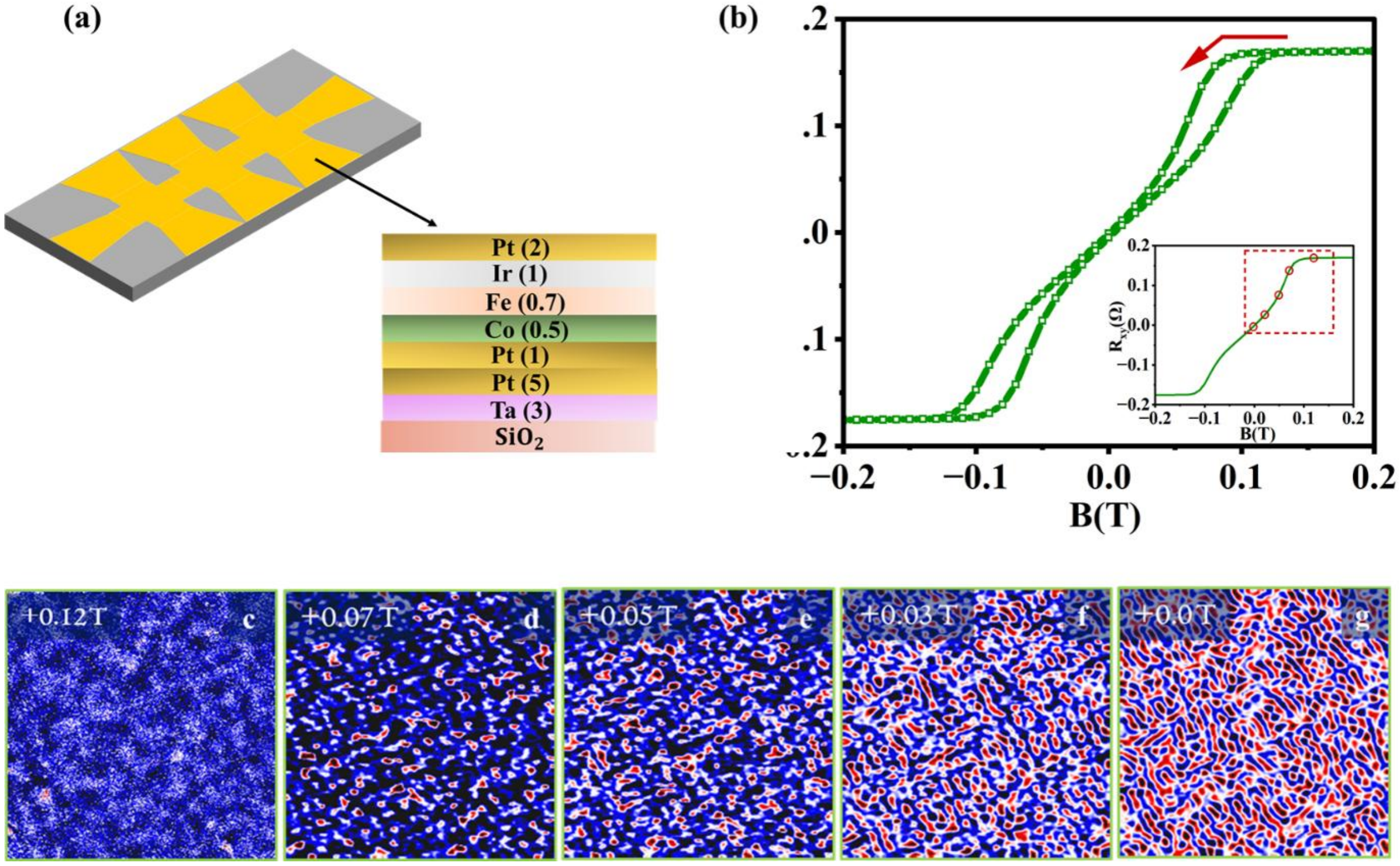

***Fig. 1.*** *(a) Schematic of the Hall bar and multilayer structure. (b) Anomalous Hall resistance $R_{xy}$ measured at 300 K at 1 mA. The inset shows the $R_{xy}$ (B) response at 300 K, with the field points shown as red circles used for the MFM. (c)-(g)MFM images of the multilayer stack acquired at different OOP fields.*

Fig. 1(b) shows the anomalous Hall resistance $R_{xy}$(B) at 300 K and at 100µA. The magnetization reverses gradually over a field range of about ±0.2 T, that is characteristic of multi-domain reversal in multilayers, and the Hall resistance reaches $R_A = 0.17\ \Omega$ at saturation. Because $R_{xy}$ averages the OOP magnetization over the Hall cross[17], the loop alone does not identify the magnetic texture. To follow the skyrmion dynamics across the full texture sequence, we therefore image by magnetic force microscopy (MFM) within the [$3 \times 3\ \mu m^2$] scan area at fields [inset of Fig. 1(b)], that sample the labyrinth, the stripe-dominated regime, the dense and isolated skyrmion states, and the near-saturated edge of the skyrmion window. [Figs. 1(c)-1(g)]. At +0.12 T the film is close to saturation, and the MFM contrast is weak and nearly uniform, with only sparse reversed features [Fig. 1(c)]. At +0.07 T, approximately 57 isolated skyrmions with a diameter of about 80 nm are present in the saturated background, [Fig. 1(d)]. As the field is lowered, the skyrmion population grows to nearly 92 at +0.05 T [Fig. 1(e)] and nearly 159 at +0.03 T [Fig. 1(f)], while neighbouring skyrmions increasingly coalesce into elongated stripe segments. At zero field the film forms the dense labyrinthine stripe pattern of the demagnetized state [Fig. 1(g)]. Multilayers of the Pt/Co/Fe/Ir type with comparable layer thicknesses host Néel skyrmions stabilized by the interfacial DMI[2, 3]. We therefore identify the isolated round domains as skyrmions, although MFM alone does not resolve their chirality.

The Hall loop and the MFM images establish where skyrmions are present, but not how they evolve in time. Because the anomalous Hall voltage is proportional to the OOP magnetization averaged over the Hall cross[17], any process that changes the number or size of skyrmions within the cross at a fixed field, such as the nucleation, annihilation or breathing of a skyrmion, or a skyrmion entering or leaving the cross, appears as a fluctuation of $V_{xy}$[11, 13, 24]. A rigid translation of a skyrmion within the cross, in contrast, changes $V_{xy}$ only weakly, through the non-uniform sensitivity of the Hall cross. The time-dependent Hall voltage is therefore a direct electrical probe of skyrmion dynamics [24].

The Hall-voltage fluctuations are measured with the AC four-probe technique[36, 37] shown in Fig. 2. A Keithley 6221 source passes an AC current of 100 µA along the channel and supplies the reference signal to the SR830 lock-in amplifier. Because the sample resistance is low, the transverse voltage $V_{xy}$ is first amplified by an SR554 transformer preamplifier, whose impedance matching to low-resistance sources minimizes the noise added by the amplification stage[36]. A Signal Recovery 5113 preamplifier then provides additional gain, and its band-pass filter, centred on the excitation frequency, rejects out-of-band pickup before the signal reaches the lock-in. Lock-in amplifier, used as a phase-sensitive demodulator, converts the resistance fluctuations around the carrier into low-frequency fluctuations of its in-phase and quadrature outputs. Both outputs are recorded for 1 hour and are digitized simultaneously by an ADC card at 1024 Hz. The in-phase output of the lock-in carries the sample noise together with the electronic background, while the quadrature output carries only the background. Both are recorded simultaneously, and the quadrature spectrum is subtracted from the in-phase spectrum to isolate the sample noise[37]. All instruments share a single ground, as indicated in Fig. 2, to avoid ground loops. Each record is decimated by a factor of 512 in three stages of eight, each preceded by an anti-aliasing filter, to a final sampling rate of 2 Hz[37]. This step

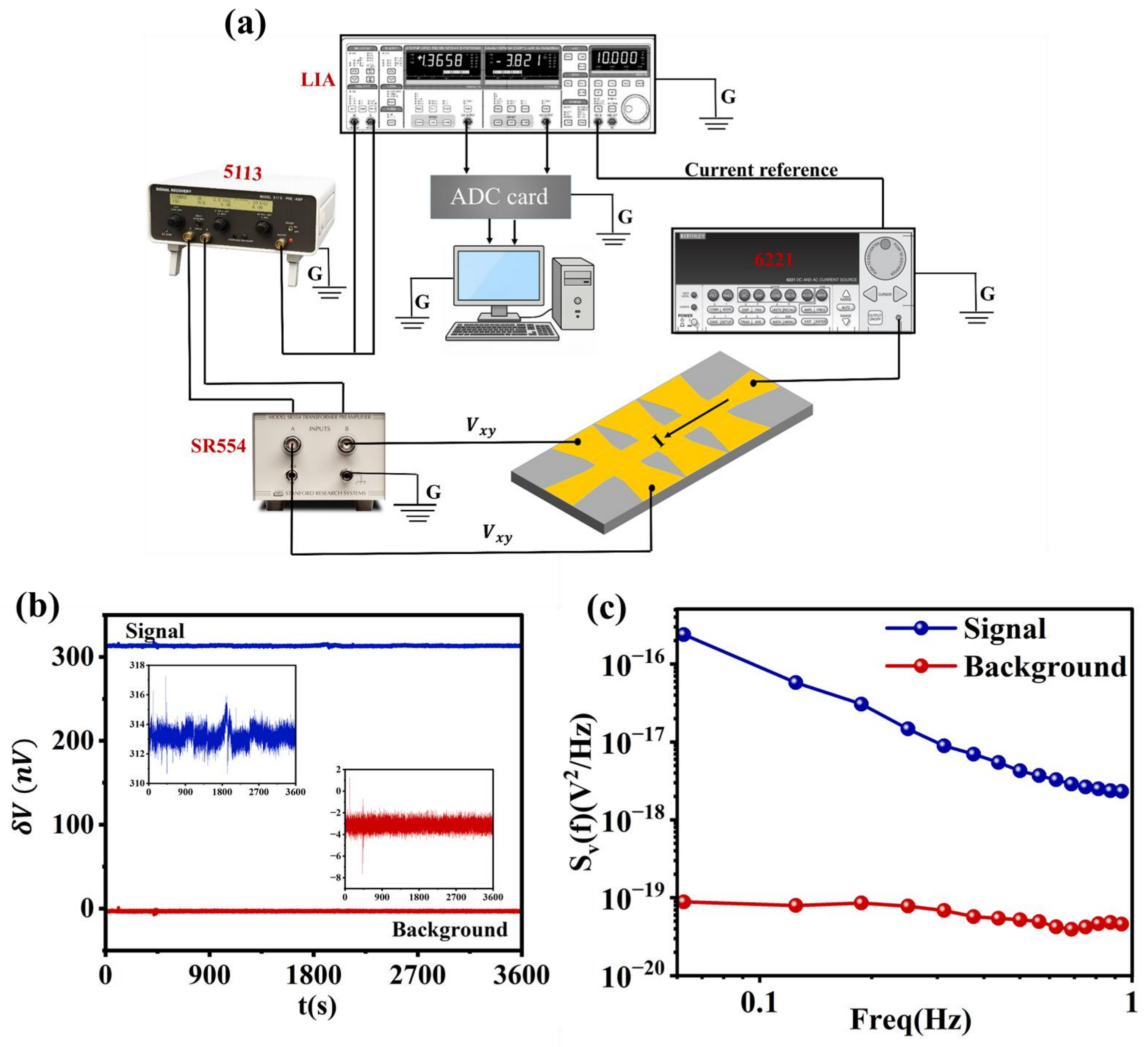

***Fig. 2.*** *Schematic of the experimental setup used for the low-frequency noise measurements at 300 K and 100µA, (b) Signal (in-phase) and background (quadrature) time series recorded over 1 hour, the insets show enlarged views of both signal and background traces, (c) Power spectral density $S_v(f)$ of the signal and background in (b)*

removes the mains frequency and its harmonics, prevents aliasing, and restricts the analysis to frequencies below 1 Hz. The power spectral density $S_v(\mathrm{f})$ is obtained from the decimated records by Welch averaging[38]. Fig. 2(b) shows representative signal and background time series at 300 K and +0.05 T, a field within the skyrmion window. The signal fluctuates about a finite mean of 313 nV, whereas the background remains at essentially zero, about -3 nV. The measurement chain therefore introduces no spurious offset, and the voltage of the signal channel arises from the sample. The enlarged traces in the insets of Fig. 2(a) show that the background contains only small resistance fluctuations about its mean, together with a few brief, isolated spikes. The spectra of the two channels are compared in Fig. 2(c). The background noise was measured simultaneously and was found to be white. The measured noise power for the background noise was found to be close to the Johnson noise, $4K_B\mathrm{TR}$. This ensures that the there is no spurious noise in the measurement system. This also removes the possibility of a changing noise contribution due to a current shunting effect.

Fig. 3(a) shows the Hall-voltage fluctuations $\delta\mathrm{V(t)}$ at each field. At 0 T and +0.03 T, the fluctuations are small and uniform throughout the record. At +0.05 T, Hall voltage remains at a given level for several hundred seconds and then jumps abruptly to another level at about 1900 s. Because $V_{xy}$ measures the OOP magnetization of the Hall cross, each level corresponds to a distinct metastable magnetic configuration, and each abrupt jump to a thermally activated transition between two such configurations[26]. Such switching between metastable magnetic states is characteristic of Barkhausen-like jumps[22, 25, 26]. The jumps occur irregularly, with long steady periods interrupted by brief bursts of rapid switching, as near 1900 s. They appear at a field where MFM shows skyrmions coexisting with stripe domains [Fig. 1(e)]. At +0.07 T, where the stripe domains have disappeared and MFM shows predominantly isolated skyrmions [Fig. 1(d)], the fluctuations are the largest. Pronounced dips and spikes occur throughout the record, so the Barkhausen-like jumps become both larger and more frequent. At +0.12 T, close to saturation [Fig. 1(c)], the voltage remains steady for about 2400 s and then drops abruptly near 2550 s. The fluctuations therefore change with field in both amplitude and form. They are uniform, where the film contains labyrinth and stripe domains, and they show Barkhausen-like switching at +0.05, +0.07 and +0.12 T, where skyrmions or reversed domains are present. To quantify these changes, we first analyse the power spectral density of the fluctuations.

Fig. 3(b) shows that at every field the spectrum follows a single power law, $S_v(\mathrm{f}) \propto 1/f^{\alpha}$, with $\alpha \approx 1.7$, so the spectral shape is nearly independent of field. An exponent of 1.7 is characteristic of anomalous Hall noise in ferromagnetic multilayers in which labyrinthine domains break up into stripe segments and isolated skyrmion-like domains as the field approaches saturation. Such an exponent appears where domains are created and annihilated, and arises from a combination of step-like Barkhausen jumps, that give a $1/f^2$ spectrum, and stationary domain-wall fluctuations, that give a 1/f spectrum[25]. This assignment is confirmed when records with and without abrupt steps are analysed separately[26]. The exponent of 1.7 in our sample is consistent with the time series of Fig. 3(a), in which abrupt jumps between metastable levels coexist with continuous fluctuations. The noise amplitude, in contrast, varies strongly with field. It is largest near saturation, at +0.12 T, and decreases systematically through the skyrmion window to zero field. The spectral shape, however, remains the same in the nearly saturated, skyrmion and stripe states, and therefore carries no signature of the skyrmion phase.

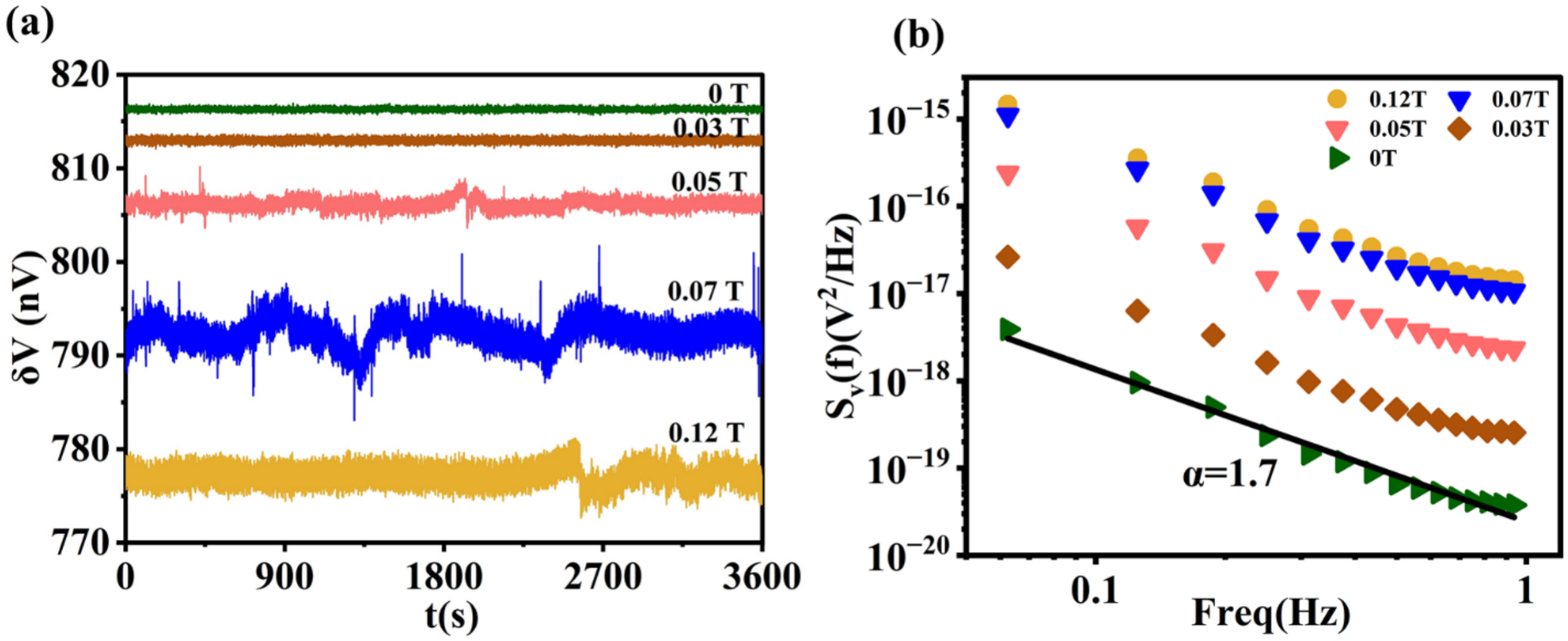

***Fig. 3.*** *Low-frequency noise at 300 K and I = 100 µA. (a) Hall-voltage fluctuations δV(t) recorded at 0, +0.03, +0.05, +0.07 and +0.12 T, offset vertically for clarity. (b) Power spectral density $S_v(f)$ at the same fields; the solid line shows the variation of $\alpha$ with frequency.*

The reason why the first spectrum is featureless becomes clear from how the Hall noise of our film is generated. The noise arises from many local magnetic objects that switch randomly between two configurations. A skyrmion can nucleate and annihilate at a pinning site, a pinned skyrmion can expand and shrink between two metastable states, or a domain-wall segment can jump between two pinned positions[13, 24]. Each switch changes the Hall voltage by the step $a$. If such a skyrmion or wall segment spends a fraction $p$ of the time in one configuration and switches at a total rate $\lambda$, its contribution to the one-sided spectrum is a Lorentzian[39],

$$S_i(f) = \frac{4a^2p(1-p)\boldsymbol{\lambda}}{[\boldsymbol{\lambda}^2+(\boldsymbol{2\pi f})^2]} \quad (1)$$

If the switching objects have widely different rates, as expected for a broad distribution of pinning strengths, and switch independently, the sum of their Lorentzians produces the observed power law in **Fig.3(b)**[18] [1]. Because each term grows as $a^2$, the first spectrum depends only on the number of switching objects multiplied by the square of their step. It therefore tells us how much the Hall voltage fluctuates, but not whether the fluctuations come from many skyrmions switching independently or from a few large collective rearrangements[19, 27], and it cannot reveal how the skyrmions in our film fluctuate. The size of a single skyrmion event shows why this distinction matters. A Néel skyrmion with circular domain whose core, of radius $r_{sk}$, is magnetized antiparallel to the surrounding background and its creation or annihilation reverses an area $\pi r_{\text{sk}}^2$, and the Hall voltage changes by

$$a = \frac{2V_{\text{sat}}\pi r_{\text{sk}}^2}{A_{\text{eff}}}. \quad (2)$$

where $V_{\text{sat}} = IR_A$ is the saturated Hall voltage and $A_{\text{eff}}$ is the effective area of the Hall cross. With $R_A = 0.17\Omega$ [Fig. 1(b)], $I = 100\mu\text{ A}, A_{\text{eff}} = 20 \times 60\mu\text{ m}^2 = 1200\mu\text{ m}^2$, and a skyrmion diameter of 80 nm, a single skyrmion changes the voltage by only about 140 pV. The nanovolt steps in **Fig. 3(a)** therefore correspond to a magnetization change nearly about seven times larger than that of a single skyrmion, so each switch between metastable levels involves either several skyrmions changing at once or the reversal of a larger domain. Whether such collective switching governs the noise as a whole cannot be decided from the first spectrum, that is insensitive to correlations between switching events. We therefore go beyond the first spectrum and analyse the second spectrum, a fourth-order statistical quantity that remains at a Gaussian reference level when the noise arises from many independent switching events, but rises above it when the switching is correlated[27, 28].

To compute the second spectrum, the voltage fluctuations are digitally band-pass filtered over a frequency band $(f_L, f_H)$ and squared point by point, that gives the instantaneous noise power in the band. The power spectrum of this fluctuating noise power is the second spectrum[27, 28, 32],

$$s^{(2)}(\text{f}) = \int_0^\infty \left\langle \Delta V_{xy}^2(t)\Delta V_{xy}^2(t+\tau) \right\rangle_t \cos(2\pi \text{f}\tau)d\tau \quad (3)$$

The band ($f_L$, $f_H$) is chosen to satisfy three conditions[28, 33]. First, squaring the band-limited signal generates components up to $2f_H$, that must remain below the Nyquist frequency 1 Hz; this requires $f_H < f_N/2 = 0.5$ Hz. Second, we use an octave, $f_H = 2f_L$, with $f_L = 0.24$ Hz and $f_H = 0.48$ Hz, that gives the widest possible range of the second-spectrum frequency, $0 < f < f_H - f_L = 0.24$ Hz. Third, squaring the filtered signal combines every pair of frequencies within the band and produces new components at their difference and at their sum. Because all frequencies in the band lie between 0.24 and 0.48 Hz, the differences fall between 0 and 0.24 Hz and form the second spectrum. The sums fall between 0.48 and 0.96 Hz, therefore, outside this range. The octave band therefore keeps the sum and difference components apart, so the second spectrum is free of mixing artefacts, and an excess above the Gaussian reference cannot arise from the analysis itself. The second spectrum is normalized by the square of the noise power in the band[28, 32],

$$S^{(2)}(\mathrm{f}) = \frac{s^{(2)}(f)}{\left[\int_{f_L}^{f_H} s_V(f)df\right]^2} \tag{4}$$

The Gaussian background is calculated using the expression[28] [23],

$$S_G^{(2)}(f) = \frac{2}{f}\frac{\ln\left[\frac{(f_H - f)(f_L + \mathrm{f})}{f_H f_L}\right]}{[\ln(f_H/f_L)]^2} \tag{5}$$

shown as the solid line in Fig. 4(a). This expression assumes an ideal rectangular band and a 1/f first spectrum. For the measured exponent $\alpha \approx 1.7$, the Gaussian reference changes only slightly at low $f_2$ and still integrates to unity over the difference band, so a deviation from the 1/f form cannot produce a substantial excess above it. An excess above Eq. (5) indicates either correlated switching or a small number of large, independent events, both of which prevent the noise from averaging into a Gaussian distribution[19, 27]. It arises either when a single event involves many skyrmions at once, such as a cluster of skyrmions nucleating or annihilating together, or when many individual skyrmions switch together in time. The overall strength of this non-Gaussian component is captured by the normalized variance of the band power[32, 33],

$$\sigma^{(2)} = \int_0^{f_H - f_L} S^{(2)}(f)d\mathrm{f} \tag{6}$$

that is close to unity for Gaussian noise[28]. Figure 4(a) shows $S^{(2)}$ at 300 K and 100 µA, together with Gaussian reference of Eq. (5). At 0 and +0.03 T, the data follow the Gaussian reference over the entire octave, so the Hall noise in the labyrinth and stripe states is Gaussian. At +0.05, +0.07 and +0.12 T, by contrast, $S^{(2)}$ lies clearly above the Gaussian reference, so the noise at these fields contains a non- component. The switch from Gaussian to non-Gaussian statistics thus occurs as the field moves from stripe states into the skyrmion window.

To examine this non-Gaussian component alone, we subtract the Gaussian reference from the measured second spectrum and obtain the excess,

$$e(f) = S^{(2)}(f) - S_G^{(2)}(f)$$

shown in Fig. 4(b). At all three fields, the excess is largest at the lowest frequency, where it reaches 17 at +0.05 T, 25 $Hz^{-1}$ at +0.12 T and 56 $Hz^{-1}$ at +0.07 T, and decreases with increasing frequency. The thus rises towards low $f_2$ rather than remaining flat, as expected for interacting rather than independent fluctuators[28, 30]. Since low frequency corresponds to slow changes of the noise power, the noise power the film rises and falls slowly in time, consistent with the slow jumps between voltage levels in Fig. 3(a). At +0.12 T, the Hall resistance is close to saturation [Fig. 1(b)] and MFM shows neither stripes nor skyrmions, only isolated reversed spots [Fig. 1(c)], yet the noise remains non-Gaussian. At this field, the film contains only sparse reversed domains, so changes of its magnetization are limited to rare events, as the nucleation or annihilation of a reversed domain, consistent with the excess being confined to $f <$ Hz. A small number of discrete events cannot average into Gaussian noise, that explains the excess at field. At +0.05 T, MFM shows a mixed state in which isolated skyrmions coexist with stripe domains formed by the coalescence of neighbouring skyrmions [Fig. 1(e)]. The excess remains above the reference up to about 0.1 Hz, but its magnitude is the smallest of the three fields consistent with part of skyrmion population having merged into stripe domains. At +0.07 T, where MFM shows predominantly isolated, round skyrmions with only a few elongated domains [Fig. 1(d)], the excess is the largest. The spikes in the +0.07 T record [Fig. 3(a)] raise the question of whether such rare events also account for excess at this field. The frequency dependence of the excess distinguishes the two cases. Rare events the noise power only on long timescales, so their contribution is concentrated at low frequencies, as at T. At +0.07 T, in contrast, the excess extends to about 0.1 Hz, showing that the noise power fluctuates a broad range of timescales and is not dominated by a few isolated events. The strongest and most non-Gaussian component therefore coincides with the isolated-skyrmion state and is consistent with persistent correlated dynamics. Above about 0.1 Hz, both $S^{(2)}$ and the Gaussian reference fall rapidly towards zero. This decrease does not mean that the fluctuations stop. But it reflects a limit of the method.

For a band of width 0.24 Hz, the second spectrum can resolve changes of the noise power only up to 0.24 Hz, and its sensitivity drops to zero as frequency approaches this limit[28].

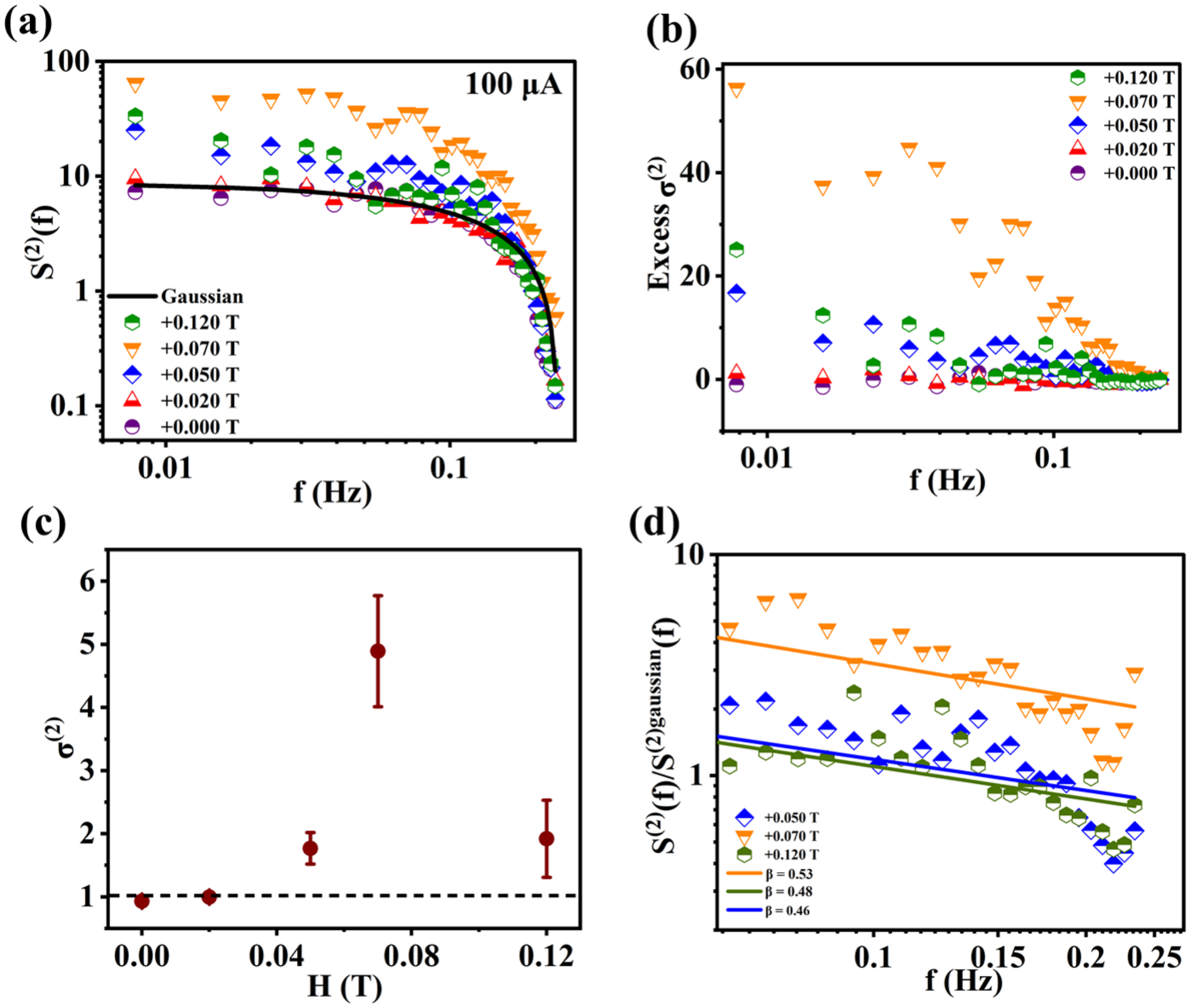

***Fig. 4.*** *(a) Normalized second spectrum for octave band 0.24 Hz - 0.48 Hz; the solid line shows the Gaussian reference, (b) Excess as a function of octave frequencies at different field point. (c) Normalized variance $\sigma^{(2)}$ as a function of field; the dashed line marks the Gaussian value. (d) $S^{(2)}/S_G^{(2)}$ aa a function of frequency at different fields; the solid lines are power-law fits with exponent $\beta$.*

To compare the fields directly, we condense each spectrum into a single number, the normalized variance $\sigma^{(2)}$ of Eq. (6)[32, 33], shown as a function of field in Fig. 4(c**)**. $\sigma^{(2)}$ equals 0.9 at 0 T and 1.0 at +0.02 T, rises to 1.8 at +0.05 T, reaches a maximum of 4.9 at +0.07 T and decreases to 1.9 at +0.12 T. Its field dependence is therefore non-monotonic, with a sharp maximum at +0.07 T, where MFM shows predominantly isolated, round skyrmions with only a few elongated domains [Fig. 1(d)]. Therfore, $\sigma^{(2)}$ does not follow the noise amplitude, that is largest at +0.12 T [Fig. 3(c)], yet $\sigma^{(2)}$ there is less than half its value at +0.07 T. Because the second spectrum is divided by the square of the band power [Eq. (4)], $\sigma^{(2)}$ does not depend on how large the noise is, but only on its statistics. A larger Hall voltage at one field therefore does not by itself produce a larger $\sigma^{(2)}$, and the field dependence of $\sigma^{(2)}$ reflects a change in the magnetic dynamics, not in the strength of the signal. The isolated-skyrmion state at +0.07 T therefore hosts the strongest correlated dynamics.

Other mechanisms that can produce non-Gaussian noise are excluded by this field dependence. The fluctuations that dominate the first spectrum give the same $\alpha=1.7$ spectrum at every field, yet $\sigma^{(2)}$ is Gaussian at 0 and +0.02 T, so they cannot account for the excess. Non-Gaussian noise can also arise from dynamical current redistribution, in which local resistance changes in an inhomogeneous film force the current to switch between different paths[33, 40]. This effect is set by the structural inhomogeneity of the film, that does not change with field, and would therefore produce an excess at all fields, contrary to the Gaussian noise observed at 0 and +0.02 T. The non-Gaussian component therefore originates from the magnetic texture itself, and its maximum in the isolated-skyrmion state points to correlations among the skyrmions.

Fig. 4(d) shows whether the correlated switching occurs at a single rate or over many rates. If all correlated switching occurred at a single rate, the excess would remain flat at frequencies below this rate, and would then drop steeply, as above it, producing a sharp change in slope at one frequency. The ratio $S^{(2)}/S_G^{(2)}(f)$ shows no such feature but decreases smoothly over the entire frequency range. A power-law fit $f^{-\beta}$ over the full interval gives $\beta = 0.53$ at +0.07 T, 0.48 at +0.12 T and 0.46 at +0.05 T, [Fig. 4(d)]. Because the sensitivity of the method decreases towards the band edge at 0.24 Hz, these values are approximate, but the absence of a sharp change in slope is evident at all fields. Such a smooth decrease arises when many switching processes with different rates contribute together, each changing slope at a different frequency. The correlated dynamics therefore involve a broad distribution of switching rates and are not governed by a single rate. Because $\beta$ varies only between 0.46 and 0.53 across the three fields, this distribution remains nearly unchanged, and the field alters only the strength of the correlated dynamics[32].

In conclusion, we have shown that the statistics of the anomalous Hall noise resolve skyrmion dynamics that remain hidden in the conventional noise spectrum. In a Pt/Co/Fe/Ir multilayer, the first spectrum follows the same exponent $\alpha = 1.7$ at all fields and its spectral shape carries no signature of the skyrmion phase. The second spectrum, in contrast, reveals a field window of non-Gaussian noise that coincides with the skyrmion phase identified by MFM. The noise is Gaussian in the labyrinth and stripe states, showing that the switching events there are independent and becomes strongly non-Gaussian in the isolated-skyrmion state, and remains weakly non-Gaussian at the saturation edge, consistent with rare nucleation events. The non-Gaussian component decays as a power law in frequency with nearly $\beta \approx 0.5$, so the correlated dynamics span a broad range of timescales. Since a single skyrmion changes the Hall voltage by only about 140 pV, the large non-Gaussian component in the isolated-skyrmion state indicates that many skyrmions switch together. Skyrmions in a disordered multilayer therefore do not fluctuate as independent particles but rearrange collectively, a behaviour that must be taken into account in device concepts that rely on the stochastic motion of individual skyrmions. More generally, the second spectrum of the Hall noise provides a purely electrical, device-scale probe of correlated magnetic dynamics, applicable to skyrmions and other spin textures that are difficult to resolve by imaging.

## Data availability

The data that support the findings of this study are available from the corresponding author upon reasonable request